# A Hippocampus-Inspired Node Index for Biomedical RAG: What Helped and What Did Not on a Small, Lexically Strong Benchmark

**Sojung Lucia Kim, Hyungil Lee, Joonmo Ahn**

Nara Information

sojung.kim@snu.ac.kr, hyungil1004@narainformation.com, jmahn.nara@narainformation.com

## Abstract

Retrieval-augmented generation (RAG) over biomedical text must find the right passage and show where it came from. Inspired by hippocampal indexing theory, we built a retrieval system over 13.9M chunks (drug labels, trial records, PubMed, PMC) that combines lexical search, a MeSH-anchored concept graph (2.9M nodes, 8.6M edges), personalized PageRank (PPR) spreading, and weighted rank fusion, and that lists the evidence trail of every answer. We ablate it cumulatively on a small, self-built 50-question benchmark (mostly drug, trial and numeric questions, which favor lexical search) whose relevance pool, extended by 548 question–chunk pairs graded by two LLM judges, covers every retrieved top-5 chunk. An in-memory node index ran at about 0.55 of the base time within the same run (probably an overestimate) and changed hit@5 by one question (0.740 vs. 0.760). Adding PPR (with our graph and seeds) lowered hit@5 to 0.600 (0 wins, 8 losses against base). Storing an evidence-chunk pointer on graph edges shrank the extra time PPR added; seeding PPR with one node per query concept recovered half of the loss (0.680), but PPR still did not beat the lexical baseline. A weight sweep shows that graph paths added no recall here and lowered P@5 once their summed fusion weight reached the lexical weight. We report these negative results, which hold for this graph, these seeds and this benchmark, and the limits of our relevance labels.

## Introduction

Biomedical RAG systems are judged on two things: whether the retrieved passages contain the answer, and whether a reader can see where each claim came from. From a memory perspective, a retrieval failure is a failure to recall: the passage is stored but is not brought back. Hippocampal indexing theory suggests a design in which a compact index links cues to stored memories (Teyler and DiScenna 1986), and HippoRAG (Gutiérrez et al. 2024, 2025) turned this idea into a graph-based retriever that spreads activation from query concepts with personalized PageRank (PPR; Page et al. 1999; Haveliwala 2002). Biomedical text carries a curated vocabulary (MeSH), and lexical search is a strong baseline (Thakur et al. 2021) because questions are full of drug names, trial identifiers, and numbers.

We ask whether a hippocampus-inspired design pays off in one setting: a MeSH-anchored graph, one family of seed rules, and a small benchmark on which lexical search is strong. We built a system without any LLM at index time and ablated it stepwise. Our contributions are: (i) a retrieval pipeline over 13.9M chunks with a user-visible evidence trail and an evidence-chunk pointer stored on graph edges; (ii) an evaluation protocol that extends a closed relevance pool (Zobel 1998; Buckley and Voorhees 2004) until every compared top-5 chunk is judged (judged@5 = 1.00), with a control for run-to-run timing drift; (iii) results, mostly negative: PPR did not help, alias expansion had no measurable effect on a benchmark with almost no synonym gaps, and the node index kept accuracy while running faster; and (iv) an analysis and a conservative design rule (with its limits) for fusing graph and lexical paths.

**Related work.** Graph-based expansion and reranking have a long and mixed record in biomedical retrieval. G-Bean ran personalized PageRank with specificity weighting over a merged ontology graph to choose query-expansion concepts (Wang et al. 2014), and Lin (2008) reranked PubMed results with PageRank over related-article networks and reported gains. A TREC clinical decision support study found PPR-based expansion over UMLS relations worse than its other runs (Zhang, He, and Fan 2015). Biased LexRank uses question-conditioned random walks over a passage-similarity graph (Otterbacher, Erkan, and Radev 2009). Our setting differs in three ways: PPR runs over a typed document–concept graph without LLM-extracted triples, its list is fused with lexical search by rank, and each edge carries an evidence pointer. We do not claim that our negative result extends to these systems.

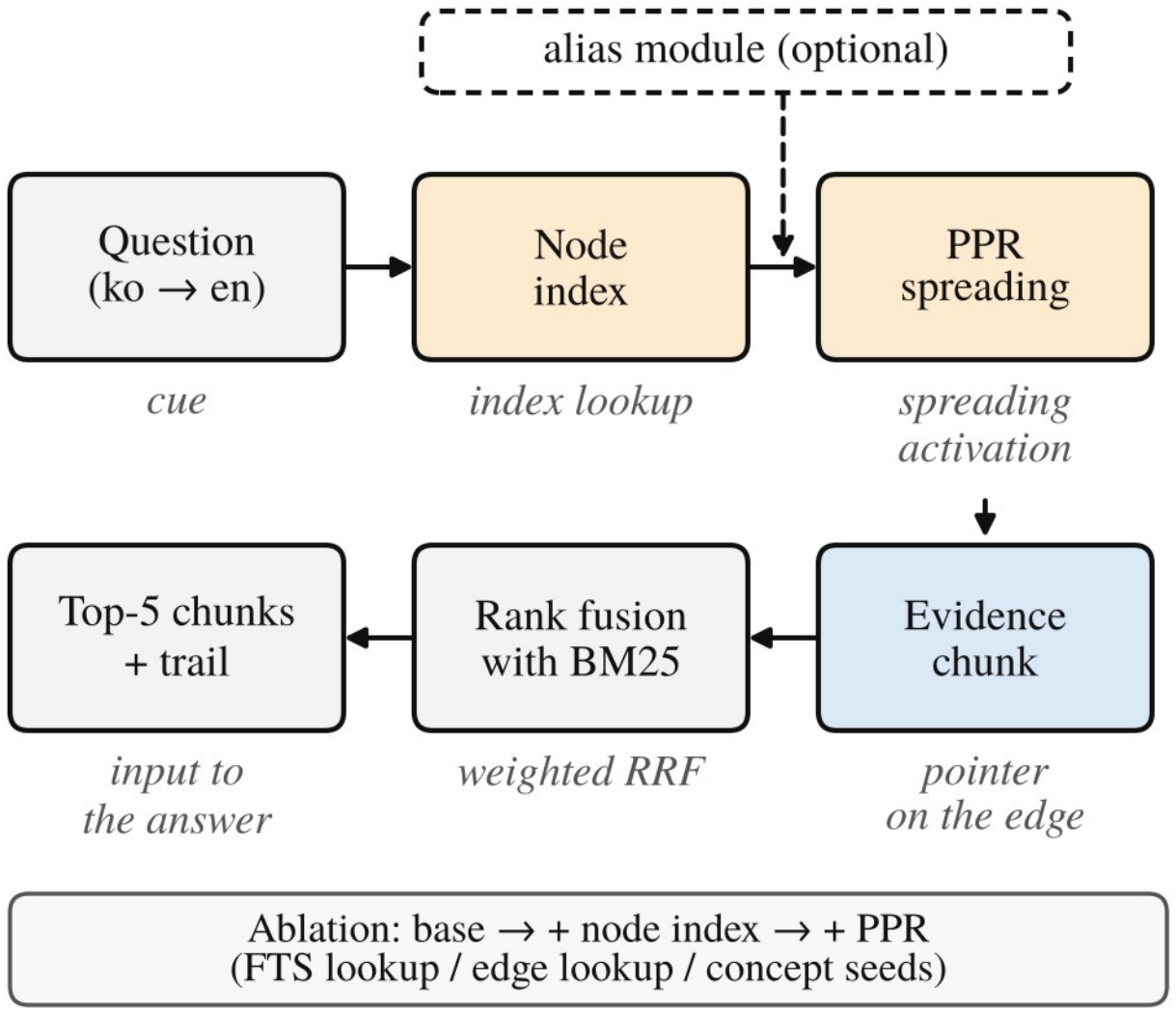

Figure 1: Retrieval at question time and the ablation steps. Italic labels give the memory analogy of the “Relation to memory neuroscience” paragraph; every answer lists which path found each chunk.

## System

**Corpus and graph.** The index holds 13.9M chunks (7.1M PMC, 2.8M PubMed, 2.5M ClinicalTrials.gov, 1.5M openFDA drug-label chunks after exact-text deduplication) in an FTS5 table. The graph has 2.9M nodes of seven types and 8.6M edges of nine relation types; 72% of edges link a document to a MeSH concept, every edge stores a pointer to a supporting chunk, none dangles, and no LLM is used to build it. Only 446 edges point to PMC chunks, so PMC full text is reached almost only by lexical search. **Node index.** An in-memory node index over all 723,849 non-paper nodes (317K trials, 204K drugs, 86K labels, 62K conditions, 29K organizations, 26K MeSH terms; 246,284 distinct words; IDF-weighted) maps the query to graph nodes. It replaces per-term SQL scans and loads once at start-up. An optional alias module (27K alias and related-term edges) adds nodes that share a concept with a matched node.

**PPR path.** By default, the highest-scoring matched nodes become seeds weighted by 1/degree, so rare concepts count more. We run PPR on the whole graph (restart 0.5, 20 iterations, hub damping), keep the top 12 paper, trial, and label documents, and pick one evidence chunk per document. *Concept seeds* are a separate variant of seed selection, not part of the node index: the query is covered greedily by up to four concepts, each represented by the one node (MeSH term, condition, or drug) that covers most of its words, and every concept receives the same seed mass instead of 1/degree. **Evidence chunk.** By default the chunk is found by an FTS5 search inside the document (*FTS lookup*). In *edge lookup*, each concept–document edge stores the chunk that supports the link (Figure 2); we take the chunk behind the concept with the most PPR mass, and fall back to FTS lookup if no pointer matches the document. **Fusion.** Lexical BM25, graph-neighbor, and PPR lists are merged by weighted reciprocal rank fusion (Cormack, Clarke, and Büttcher 2009): $\text{score}(c) = \Sigma\, w/(60 + \text{rank})$ over the paths that return chunk c, with weights 1.0 (lexical), 0.4 (graph), and 0.8 (PPR) in the experiments below. The **evidence trail** lists each chunk with its fused score, per-path ranks, seeds, and timings.

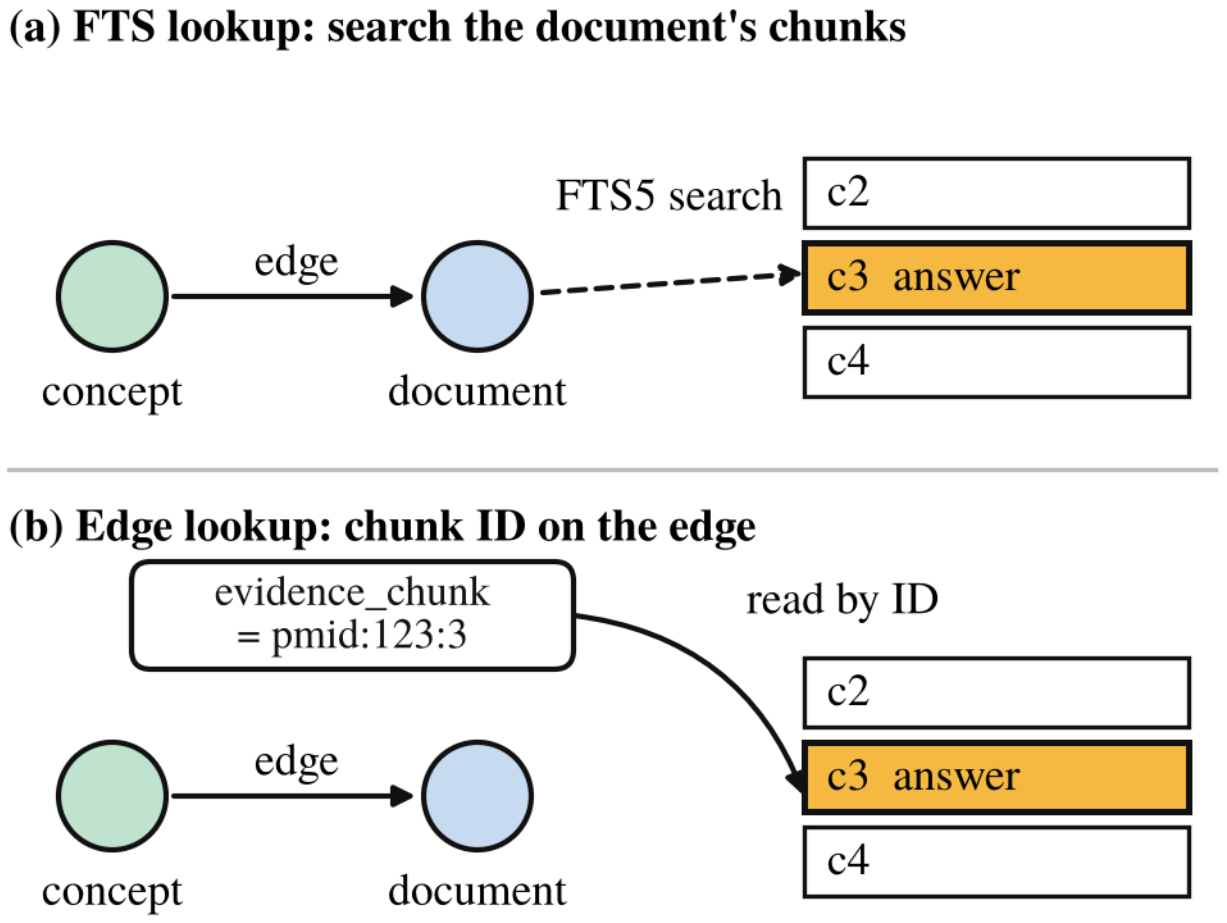

Figure 2: Two ways to pick the evidence chunk of a candidate document. In edge lookup the chunk ID is stored on the edge, so no search runs when the pointer is usable.

**Relation to memory neuroscience.** We do not claim that the system models the brain; the correspondence is an analogy that helped us read the results. Hippocampal indexing theory proposes that the hippocampus stores an index that points to the neocortical patterns representing an episode, so that a partial cue reactivates the index and, through it, the distributed content (Teyler and DiScenna 1986; Teyler and Rudy 2007). In our graph an edge plays the role of an index entry: it links two concepts and carries a pointer to the source passage, which stays in a separate store. Spreading activation from the query concepts follows the spreading-activation account of semantic memory (Collins and Loftus 1975) and the use of PPR in HippoRAG; we claim neither as new. Unlike HippoRAG, whose graph is built from LLM-extracted triples, ours is the MeSH-anchored graph above, so we test PPR on a different graph, not HippoRAG itself. Our pointers are static, with no consolidation or decay, and the analogy predicts that spreading activation should help recall, but PPR lowered hit@5 here, so our results do not support that prediction; the speed gain of the node index is an engineering effect of keeping names in memory, not a test of the theory.

## Evaluation Protocol

**Benchmark.** kga-bench has 60 questions; 50 (36 English, 14 Korean translated for retrieval) have at least one relevant chunk and are scored; the other ten (abstention questions, latency probes, and two with no relevant chunk in the pool) are not. Four of the 50 mention a neurological disease (two are the same Huntington question in both languages). The questions were written by the authors from the contents of the corpus, not drawn from a query log or a public benchmark; most ask for a term, a drug, a trial identifier or a number, which favors lexical matching, and relation-seeking questions are few. The 14 Korean questions were written from topics that an anonymous expert group, in a group meeting, judged worth analyzing, including translation performance. Each question has graded chunk judgments (0–2); a chunk is relevant at grade $\geq 2$. The original pool (v0.1) was graded by two LLM judges with spot checks by a human. **Pooling.** Judgments cover the top-5 chunks of every system compared, so an unjudged chunk would count as non-relevant and favor systems that resemble earlier pools. We therefore report judged@5 and extended the pool until every row of Table 1 reached judged@5 = 1.00. The extension (v0.2) adds 548 question–chunk pairs (467 for the systems of Table 1 and 81 for the weight sweep), each graded once by each of the two judges with the same prompt (model names and prompts are in the supplement); no human graded them. The label is the human grade where one exists and otherwise the grade of the larger judge. The two judges agree on relevance for 93% of the 2,109 pairs (linear weighted $\kappa = 0.76$). **Systems.** Only retrieval is run: five evidence chunks per question, no LLM answer and no query retry, so answer accuracy is not measured. *base* is lexical BM25, a graph path (query words matched to node names by substring, one-hop neighbors; fusion weight 0.4), weighted RRF, and a drug-name filter. Steps are cumulative. *+ node index* adds the node index together with parallel document lookup, English stop-word trimming, and a soft drug filter (the filter would otherwise empty the evidence); we did not ablate these parts separately, so the step is a bundle. *+ PPR* adds PPR (weight 0.8) to that step. FTS or edge lookup and the seed variant are set for a whole run. **Metrics.** hit@5 is the share of questions with a relevant chunk among the five returned; P@5 the share of returned chunks that are relevant; nDCG@5 gives a chunk of grade $g$ the gain $2^g - 1$; judged@5 the share of returned chunks that have a judgment. We also report win/loss (W/L) against base on the same questions and percentile-bootstrap 95% intervals over questions (2,000 resamples). Because absolute times drift with server load, time is the median over questions of the ratio to the base step of the same run.

**Environment.** All runs used one shared CPU server (no GPU), one query at a time; other jobs shared the host, so we report time as a ratio to the base step of the same run. Korean questions were translated once and cached, so all configurations saw identical queries. Questions, judgments, prompts, and scripts are in the supplement.

| System | hit@5 [95% CI] | P@5 | nDCG@5 | W/L | Time vs. base [95% CI] |
|---|---|---|---|---|---|
| base | .760 [.64,.86] | .428 | .626 | – | 1.00 |
| + node index | .740 [.62,.84] | .432 | .636 | +0/−1 | .55 [.44,.61] |
| + PPR (FTS) | .600 [.46,.74] | .276 | .434 | +0/−8 | .73 [.70,.79] |
| + PPR (edge) | .580 [.44,.72] | .272 | .432 | +0/−9 | .66 [.63,.71] |
| + PPR (edge, concept seeds) | .680 [.56,.80] | .324 | .475 | +0/−4 | .67 [.60,.69] |

Table 1: Cumulative ablation on kga-bench v0.2 (50 questions; judged@5 = 1.00 in every row); each row includes the steps above it, so PPR rows include the node index. W/L: questions won/lost against base of the same run. Time: median over questions of the ratio to the base step of the same run; rows 4–5 use the base of the edge-lookup runs. FTS and edge: how the evidence chunk is picked (Figure 2). hit@5 for Korean/English questions: .79/.75, .79/.72, .71/.56, .57/.58, .71/.67.

## Results

Table 1 gives the ablation; base and node index are nearly the same under both lookups (identical top-5 sets for 49 and 48 of 50 questions) and are shown once. The node-index step changed hit@5 by one question (+0/−1). Alias expansion gave scores identical to the node index (0.740) and is omitted: the benchmark has almost no synonym-gap questions, so its effect is unmeasured, not shown to be zero. Adding PPR at the default weight lowered hit@5 by 0.16 against base (0.14 against the node-index step) and lost on eight questions without winning any (exact sign test $p = 0.008$); with edge lookup the result was similar (0.580, nine losses, $p = 0.004$). Run alone on the node-index step, the paths reach hit@5 of 0.740 (lexical), 0.100 (graph), and 0.040 (PPR).

**Time.** The node-index step ran at 0.55 of the base time. Base runs first with the coldest caches, so this probably overstates the gain: two edge-lookup runs doing identical work differed by 7–11%. The intervals in Table 1 cover variation over questions only, not this drift. Edge lookup shrank the time PPR added from about 0.18 of the base time (FTS lookup) to 0.05 (word seeds) or 0.09 (concept seeds). In those two runs the node-index step took about 0.61 and 0.58 of their base, so rows 4–5 of Table 1 do not share row 2's 0.55.

**Seeds.** Edge lookup did not repair PPR. Concept seeds raised PPR (edge lookup) from 0.580 to 0.680, recovering 56% of the loss against base (6 questions gained, 1 lost, $p \approx 0.13$), but PPR stayed below base (0 wins, 4 losses, $p \approx 0.13$): we can neither show it better than base nor equal to it.

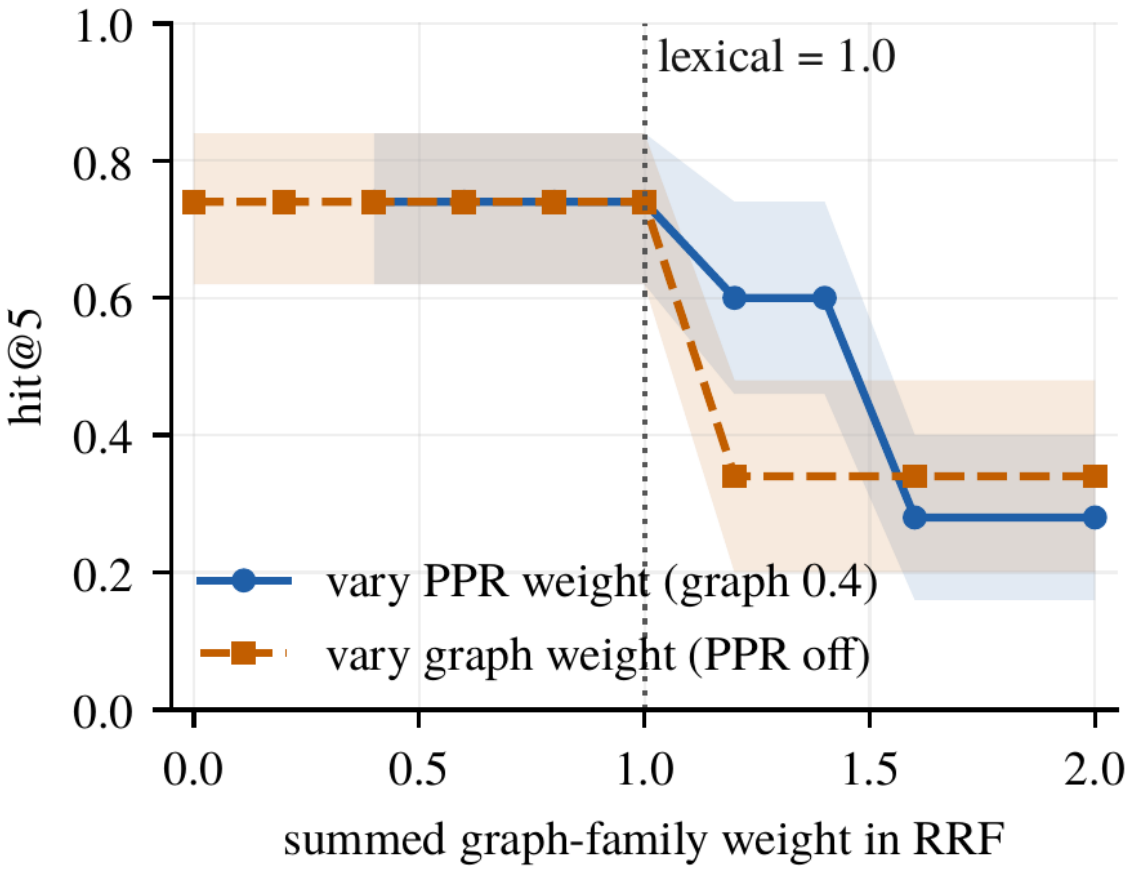

Figure 3: hit@5 versus the summed fusion weight of graph-family paths (bands: 95% bootstrap CI). Solid: PPR weight varied with graph weight 0.4 ($x = 0.4$ + PPR weight). Dashed: graph weight varied with PPR off. Both curves use the node-index step with FTS lookup and default seeds.

**Weight sensitivity.** Figure 3 sweeps the fusion weights on the node-index step with FTS lookup and the default seeds (all 17 points have judged@5 = 1.00). With PPR off, hit@5 stays at 0.74 up to graph weight 1.0 and falls to 0.34 from 1.2 on (20 losses, no wins against weight 0). With graph weight 0.4, it stays at 0.74 up to a PPR weight of 0.6 (summed 1.0), is 0.60 at summed 1.2 and 1.4 (7 losses), and 0.28 from 1.6 on (23 losses). P@5 reacts earlier: it stays at 0.432 up to a summed weight of 0.8 and drops to 0.37 (PPR) or 0.33 (graph) at 1.0. No graph-family path ever added a question that lexical search missed. We did not repeat the sweep with edge lookup or concept seeds.

## Why PPR May Not Have Helped

**Fusion arithmetic.** With reciprocal rank fusion, a candidate found by one path alone at rank 1 scores at most $w/61$. To displace the fifth lexical result ($1/65$) it needs $w > 0.94$, nearly the lexical weight. Below that, graph-family paths can act only on chunks that other paths also return, where scores add. At $0.4 + 0.8 = 1.2$, a chunk found by both graph-family paths outscores a chunk that lexical search ranks first. Design rule (conservative): keep the summed weight of graph-family paths strictly below the lexical weight, and below $61/65 \approx 0.94$ of it if graph-only chunks should never enter the top five. A sum below the lexical weight is not sufficient on its own, because a single highly ranked graph candidate with $w > 0.94$ can already displace a lexical result. In our sweep hit@5 stayed at 0.74 up to equality, but P@5 had already fallen at a summed weight of 1.0 (0.37 for PPR and 0.33 for graph, against 0.432), and the hit@5 plateau is expected only because no graph-family path added a question that lexical search missed. Where graph paths do add recall, a low weight could suppress it. The rule is an observation from this sweep, not a general bound.

**Seed weighting and the neurological questions.** The four neurological questions show the effect. For the relation question asking which drugs are studied for both Alzheimer's and Parkinson's disease (q033), lexical search listed two relevant chunks in its top 20, while the graph and PPR lists held none: every judged chunk in them was a trial record, and seven of nine were graded 1 (on the disease, not the drug). At PPR weight 0.8 the fused top five became five trial records, none graded 2; the Parkinson drug question (q031) lost its hit the same way.

**Convergence.** The case for spreading activation is that mass accumulates where paths from several query concepts meet. Our seeds do not support this: matched nodes are chosen word by word and weighted by rarity, plain PPR sums seed contributions (an OR, not an AND), and one rare seed can hold most of the mass. Over the 50 questions the top-12 lists of the PPR and graph-neighbor paths overlap only partly (mean Jaccard 0.25, 95% CI 0.18–0.32), and each overlaps lexical search almost not at all (Jaccard below 0.01); both lean toward trial records and PubMed abstracts and return almost no PMC text.

## Limitations

Relevance labels come from two LLM judges of one model family, an approach that is useful but contested (Thomas et al. 2024; Soboroff 2024); the 548 added pairs have no human grade, and biases shared by the judges would not show in their agreement. With 50 questions, intervals are wide and the neurological group has four, so we make no claim about brain disease. Korean scores depend on one LLM translation (re-translation changed 11 of 14). Timing ratios come from single runs, and the node-index step bundles several changes. We did not count how often edge lookup fell back to FTS. Lexical search missed the top five on 13 of 50 questions (seven on PMC sections); graph and PPR lists held no relevant chunk for any of them. Because the graph reaches PMC through only 446 edges, our PPR result partly reflects coverage and not only the ranking method; we have not yet separated questions whose relevant chunks the graph can reach from those it cannot. We also compared no dense or learned retriever and did not run HippoRAG itself. We used only public records; no patient data are involved.

## Conclusion

In a lexically strong biomedical setting, what paid off in a hippocampus-inspired design was the node index, which kept accuracy while running faster (an engineering gain). The evidence trail makes answers inspectable, though we did not evaluate it. Whole-graph PPR did not help on this benchmark; it lowered P@5 at a summed weight equal to the lexical weight and hit@5 above it; concept seeds reduced the loss but did not remove it. Alias expansion had no measurable effect here. We suggest graph paths as supporting evidence, with better seed selection. These conclusions are limited to this graph, these seeds and a small benchmark that favors lexical search.